\documentclass[9pt,journal,twoside]{IEEEtran}
\usepackage[nocompress]{cite}
\usepackage{amsmath,amssymb}
\usepackage{graphicx}
\usepackage[hidelinks]{hyperref}
\usepackage{booktabs}
\usepackage{array}
\usepackage{xcolor}

\definecolor{figMeasure}{HTML}{CFE3F2}   % domain 1  (light blue)
\definecolor{figProgress}{HTML}{F7E1C4}  % domain 2  (light amber)
\definecolor{figPredict}{HTML}{D6EAD9}   % domain 3  (light green)
\definecolor{figInk}{HTML}{2F3438}       % primary rule / text
\definecolor{figInkSoft}{HTML}{6B7278}   % secondary text
\definecolor{figAccent}{HTML}{9E3A46}    % thesis / gap accent
\definecolor{figAccentBg}{HTML}{F7E7E9}  % accent fill
\definecolor{figBarLo}{HTML}{9DB8CC}     % achieved
\definecolor{figBarHi}{HTML}{3E6484}     % deployed
\definecolor{figMute}{HTML}{F2F3F4}      % not achieved

\usepackage[most]{tcolorbox}
\usepackage{enumitem}
\usepackage{float}
\usepackage{placeins}

\newtcolorbox{outstandingquestions}{
  colback=figMute, colframe=figInkSoft, boxrule=0.8pt, arc=2pt,
  left=6pt, right=6pt, top=6pt, bottom=6pt,
  title={\textbf{Outstanding Questions}}, fonttitle=\normalsize}

\definecolor{abbrgreen}{rgb}{0.776,0.937,0.808}
\definecolor{abbrcyan}{rgb}{0.749,0.937,1.000}
\definecolor{abbrorange}{rgb}{1.000,0.835,0.725}
\definecolor{abbryellow}{rgb}{1.000,0.953,0.690}
\definecolor{abbrpurple}{rgb}{0.863,0.776,1.000}

\def\BibTeX{{\rm B\kern-.05em{\sc i\kern-.025em b}\kern-.08em
    T\kern-.1667em\lower.7ex\hbox{E}\kern-.125emX}}

\begin{document}
\bstctlcite{IEEEexample:BSTcontrol}

\title{Longitudinal Structural MRI in Alzheimer's Disease: Bridging Measurement, Progression Modeling, and Prediction}
\author{Md~Kawsar~Mahmud~Khan~Zunayed,
Abdullah~Al~Shafi,
Sumaiya~Rahim~Suma,
and~Sk.~Imran~Hossain,~\IEEEmembership{Member,~IEEE}
\thanks{This work has been submitted to the IEEE for possible publication. Copyright may be transferred without notice, after which this version may no longer be accessible.}
\thanks{This work received no specific grant
from any funding agency in the public, commercial, or not-for-profit sectors.
\textit{(Md Kawsar Mahmud Khan Zunayed, Abdullah Al Shafi, and Sumaiya Rahim
Suma contributed equally to this work.) (Corresponding author: Sk. Imran
Hossain.)}}
\thanks{The authors are with the Department of Computer Science and Engineering,
Khulna University of Engineering \& Technology, Khulna 9203, Bangladesh (e-mail:
zunayedofficial@gmail.com; abdullah.shafi99@gmail.com;
sumaiya.rahim234@gmail.com; imran@cse.kuet.ac.bd).}
}

\maketitle

%% -----------------------------------------------------------------------
\begin{abstract}
Alzheimer's disease (AD) evolves over years before overt dementia, making
longitudinal structural magnetic resonance imaging (MRI) valuable for measuring
anatomical change and modeling patient trajectories. This review critically
synthesizes three partly disconnected methodological traditions: morphometric
quantification of atrophy, disease progression modeling, and prediction of
clinical transition or future outcomes. We show how the field moved from pairwise
change measures toward latent disease time and subtype-aware models, and we
examine how incompletely these concepts have transferred to contemporary deep
learning. In the studies we examined, the principal barrier to clinical translation is
evidence quality rather than model complexity. Heterogeneous cohorts, endpoints, and
evaluation designs limit comparison; external-cohort evaluation is reported in some studies but varies in design; calibration and uncertainty reporting are
uncommon; and we identified no prospective evaluation in routine care. We further distinguish T1-weighted atrophy measurement from the
MRI sequences used for amyloid-related imaging-abnormality surveillance, and
discuss why treatment-related volume changes complicate interpretation of atrophy
as an efficacy marker. We conclude with a prioritized agenda for harmonization,
subtype-aware prediction, longitudinal pretraining, calibrated time-to-event
forecasting, and prospective multisite clinical evaluation.
\end{abstract}


%% -----------------------------------------------------------------------

%% -----------------------------------------------------------------------
\section{Introduction}
\label{sec:introduction}

\begin{figure*}[!t]
\centering
\includegraphics[width=\linewidth]{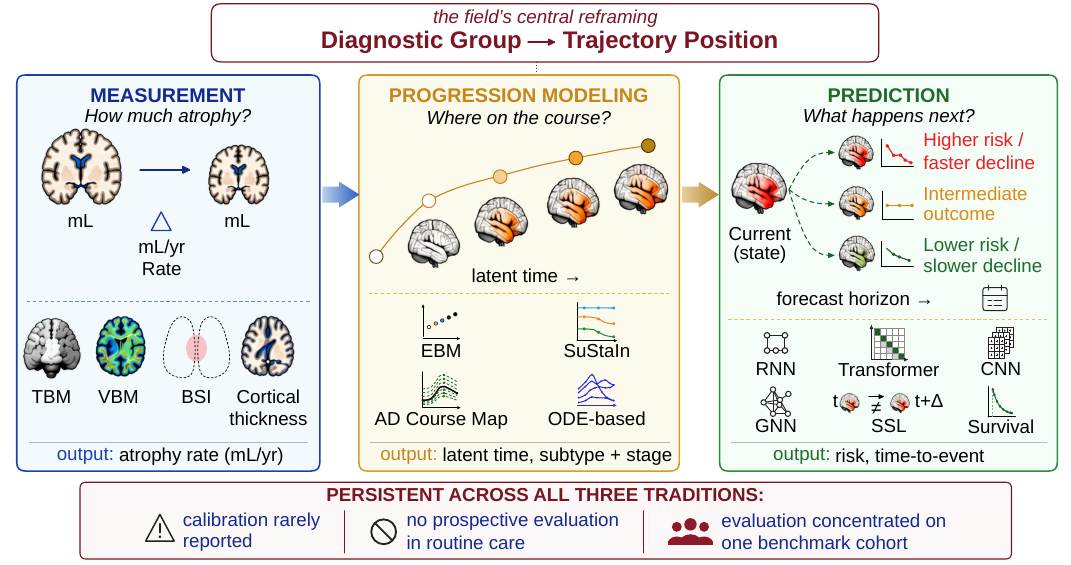}
\caption{The conceptual arc of longitudinal MRI research in Alzheimer's disease.
Measurement quantifies atrophy between scans (left). Progression modeling reframes
the analytic unit from diagnostic category to position along a latent disease
trajectory (center), which we identify as the field's central conceptual advance.
Prediction forecasts future clinical state from that position (right). The lower
banner summarizes the reviewed studies: calibration is rarely reported, we identified no
prospective evaluation in routine care, and evaluation is largely on ADNI.
Units are schematic: tensor-based morphometry (TBM) gives Jacobian-based
percentage change, voxel-based morphometry (VBM) gray matter maps, the boundary
shift integral (BSI) volume change, and cortical thickness mm/yr. ADNI: Alzheimer's
Disease Neuroimaging Initiative; EBM: event-based model; SuStaIn: Subtype and
Stage Inference; ODE: ordinary differential equation; RNN, CNN, GNN: recurrent,
convolutional, and graph neural networks; SSL: self-supervised learning.}
\label{fig:vision}
\end{figure*}

\IEEEPARstart{A}{n} estimated 57 million people worldwide were living with dementia in 2021,
and Alzheimer's disease (AD), the most common form of dementia, may contribute to
60--70\% of cases~\cite{who2023}. The pathological cascade of AD begins silently years
before symptoms emerge~\cite{jack2010}. That presymptomatic window is where
intervention is expected to yield the greatest benefit. The phase 3 trials behind the approvals of lecanemab~\cite{vandyck2023} and donanemab~\cite{sims2023} have sharpened the need for accurate staging and longitudinal monitoring in
biomarker-confirmed early AD. Eligibility itself rests on clinical stage and
confirmation of amyloid pathology; atrophy rates derived from magnetic resonance imaging (MRI) are better viewed as
candidate tools for prognostic stratification and response assessment than as
required selection criteria. Structural MRI remains central to that monitoring,
being widely available and established as sensitive to neurodegeneration.

Under the biological framework used in AD research, biomarkers are grouped
into amyloid (A), tau (T), and neurodegeneration (N) categories, which the 2024
revision~\cite{jack2024} retains while adding inflammatory, vascular, and
$\alpha$-synuclein categories. Structural MRI is an
N marker: it captures the downstream anatomical consequences of pathology rather
than the pathology itself, which makes amyloid and tau positron emission
tomography (PET) and their fluid equivalents the more disease-specific tests.
What MRI offers in exchange is spatial resolution, reproducibility, wide
availability, and a natural longitudinal readout at low cost and with no radiation
burden.

The quantity it measures is brain atrophy: volume loss in the hippocampus,
entorhinal cortex, and a characteristic neocortical pattern, among the most
robust biomarkers of AD-related neurodegeneration~\cite{jack2004}. Serial
acquisition turns that static measurement into an atrophy \emph{rate}, which can separate diagnostic groups more sharply than a single cross-sectional volume,
though the size of that advantage varies with region, segmentation protocol,
follow-up interval, and cohort composition. This advantage of longitudinal over
cross-sectional design is what has sustained three decades of methodological
work.

The field has passed through several transitions. The 1990s and 2000s established
the canonical morphometric methods: tensor-based morphometry (TBM), voxel-based
morphometry (VBM), and the boundary shift integral (BSI)~\cite{leow2006,hua2011,leung2012}. The Alzheimer's Disease Neuroimaging Initiative
(ADNI) then made standardized cohorts available from 2004~\cite{weiner2017},
enabling the probabilistic staging frameworks that followed~\cite{fonteijn2012,young2018sustain,venkatraghavan2019} and, more recently, the
proliferation of longitudinal deep learning architectures~\cite{nguyen2020,chen2024longformer}. Section~\ref{sec:methodological_evolution}
returns to this arc and to the limitation that drove each transition.

Within neuroimaging, our focus on structural MRI sets aside functional MRI,
which measures hemodynamic correlates of neural activity, and diffusion MRI, which probes
microstructural integrity. Multimodal integration recurs throughout the
literature, and we treat it in Section~\ref{sec:domain3j}, but structural MRI
remains the modality against which longitudinal change is quantified.

This review connects the three lineages, examining where their assumptions and
evaluation practices align or diverge. The closest existing reviews each center on
one of them. Young \textit{et al.}~\cite{young2024review} survey data-driven progression models but treat
measurement and prediction as context. Borchert \textit{et al.}~\cite{borchert2023} survey 255 studies of artificial intelligence in dementia
neuroimaging, framed around classification rather than measurement or
continuous-time modeling, and spanning several modalities rather than
longitudinal structural design. Reviews of mild cognitive impairment (MCI) to AD
conversion prediction~\cite{valizadeh2025} and of brain age~\cite{wu2024brainage} are narrower still.

Closest in spirit is Alexandersen
\textit{et al.}~\cite{alexandersen2026}, who argue that computational
neurodegeneration research has split into two traditions, one modeling neuronal
dynamics and one modeling disease biology, and that progress requires
integrating them. We make a structurally similar argument for a different
partition of the field: three traditions, divided by the question each asks rather
than by what they simulate. None of these reviews treats measurement, progression modeling, and prediction together. One conceptual commitment, locating
a patient on a continuous trajectory rather than in a diagnostic category, arose
in progression modeling, and we trace how far the other two traditions have taken it up.

These three traditions developed largely in isolation from one another.
Fig.~\ref{fig:vision} sets out their arc: what each
tradition asks, what it returns, and the evaluation gap common to all three.
Our scope covers structural MRI measurement and atrophy quantification
(Domain~1, 22~papers), disease progression modeling (Domain~2, 13~papers), and
predictive models for early detection and clinical-stage conversion
(Domain~3, 36~papers). Purely cross-sectional diagnostic studies, functional MRI, and diffusion MRI are excluded;
baseline-MRI prognosis and progression models fit to cross-sectional data enter only
when they infer change or progression (Section~\ref{sec:scope}).

\subsection*{Why Structural MRI, and Why Now}
\label{sec:scope_defence}

A reasonable objection to a review of structural MRI in 2026 is that the field
has moved past it. The 2024 revised diagnostic criteria~\cite{jack2024} place
amyloid and phosphorylated tau markers at the diagnostic core and treat neurodegeneration, the axis structural MRI measures, as a non-specific
biomarker that also occurs in other brain diseases. Plasma assays have advanced in parallel. A meta-analysis of 113 studies and
29,625 individuals identifies plasma p-tau217 as the highest-performing blood
marker for biologically defined AD~\cite{therriault2025}. In cognitively unimpaired adults, as a stand-alone test, it classifies amyloid-$\beta$
status with an overall accuracy of 81\%~\cite{salvado2025}; a confirmatory second test
is needed where high accuracy is required. For diagnosis, a blood test can now do part of what once required amyloid PET.

Blood tests change what MRI is needed for; they do not remove the need for it. Diagnosis and
progression measurement are different problems: a plasma marker can indicate that AD pathology is present, with performance that
depends on the assay and population, but not which cortex is thinning, how fast, or whether
the pattern is typical. Structural MRI resolves where degeneration is occurring
and yields the annualized rate used as a secondary endpoint in trials. It also underpins safety monitoring under
anti-amyloid therapy and supplies the staging dimension that the revised
criteria themselves retain.

Two distinctions matter here. First, longitudinal T1-weighted
imaging quantifies regional and whole-brain volume change, whereas surveillance
for amyloid-related imaging abnormalities relies primarily on T2-FLAIR and
susceptibility-sensitive T2*-weighted gradient-echo or susceptibility-weighted
sequences, with diffusion-weighted imaging where clinically indicated. The latter
establishes the clinical importance of MRI broadly but lies outside this review's
focus on longitudinal structural measurement. Second, treatment-related change in brain volume may not map monotonically onto
neuronal loss, and it differs by drug class. In a meta-analysis of anti-amyloid
trials, secretase inhibitors accelerated hippocampal and whole-brain volume loss
relative to placebo, monoclonal antibodies that cause amyloid-related imaging
abnormalities accelerated ventricular enlargement, and lecanemab and donanemab
were associated with greater whole-brain volume loss~\cite{alves2023}.
Whether this reflects fluid shifts, plaque removal, or genuine tissue loss remains
contested. A larger
MRI-derived volume decrease therefore cannot be read directly as faster
neurodegeneration, and atrophy measures should not be treated as surrogate
efficacy endpoints without mechanistic and clinical validation. The question this
review addresses is not whether structural MRI establishes the molecular pathology of AD, which it
cannot do alone, but how well the field measures and models the
neurodegenerative trajectory once pathology is established. The answer matters more now that treatment decisions depend on where a patient
sits along that trajectory.

\subsection*{Contribution and Perspective}
\label{sec:contributions}

Our treatment differs from existing surveys in four respects. We span all three
methodological traditions rather than treating any in isolation, which lets us
trace how ideas propagate between them or fail to. We draw an explicit contrast
between classical statistical and deep learning approaches within each
subcategory. We extend coverage through March 2026, including individualized ordinary differential
equation (ODE) models, longitudinal self-supervised
pretraining, and future-anatomy forecasting. Finally, we take a position: methodological sophistication
has substantially outpaced evidence of clinical utility, a case we develop in
Section~\ref{sec:discussion} and distill in the Outstanding Questions box.

The paper is organized as follows. Section~\ref{sec:scope} describes the scope
of the review and its taxonomic framework. Sections~\ref{sec:domain1},
\ref{sec:domain2}, and \ref{sec:domain3} present each domain in detail.
Section~\ref{sec:discussion} synthesizes cross-cutting themes and open challenges.
Section~\ref{sec:conclusion} concludes.

%% -----------------------------------------------------------------------
\section{Scope and Organization}
\label{sec:scope}

This is a structured critical narrative review. We draw on the longitudinal AD-MRI
literature indexed in PubMed, IEEE Xplore, and Google Scholar, together with the proceedings of MICCAI and its workshops, IEEE ISBI, IEEE BIBM,
WACV, CHIL, MLHC, and NeurIPS, spanning 1995 through March 2026. We count
as primary studies those in which structural MRI is an input or modeled outcome and
the question concerns change or progression. 

We distinguish (i) studies that measure
or model change using repeated structural MRI, (ii) MRI-based staging or prognosis
studies that infer progression without repeated MRI at prediction time, and (iii)
adjacent methodological or clinical context; only (i) and (ii) enter the counts.
Studies cited only to support a general statement are not counted. Reviews and
meta-analyses are secondary evidence, and recent secondary literature
is cited where it bears directly on the synthesis. Work built on functional MRI,
diffusion imaging, PET, cerebrospinal fluid, or clinical scores without structural MRI, and general-purpose methods without an AD
application, are cited only as context, and several such methods are noted in the Supplementary Materials. We include peer-reviewed studies only. Studies are dated by first online
publication; for records identified within the search window, we cite the version of
record available when publication status was re-checked in October 2026. Secondary
and context sources are not restricted to the search window. The corpus is
selected to represent how the field reasons about time; the counts in
Table~\ref{tab:summary} describe that corpus, not field-wide prevalence.

\subsection{Taxonomic Framework}

We organize the discussion into three methodological domains.
Domain~1 covers structural MRI measurement and atrophy quantification,
subdivided into (1a)~morphometric measurement methods using TBM, VBM, and BSI,
(1b)~atrophy trajectory and regional studies, and (1c)~longitudinal cortical
thickness analyses. Domain~2 covers disease progression modeling, subdivided into
(2a)~statistical and event-based models and (2b)~deep learning progression models;
two review articles providing background context are noted separately.
Domain~3 covers predictive models, subdivided by architectural family. Two
subcategories are non-deep-learning: (3a)~conversion prediction and (3b)~brain
age as a biomarker. The remaining eight are neural: (3c)~recurrent networks,
(3d)~transformers, (3e)~convolutional networks, (3f)~self-supervised and
representation learning, (3g)~generative models, (3h)~graph neural networks,
(3i)~deep survival approaches, and (3j)~multimodal longitudinal forecasting.

Table~\ref{tab:summary} summarizes how the reviewed work distributes across
these domains and across the classical/deep-learning divide. Supplementary Table~S1 inventories the cohorts on which that work rests. ADNI
dominates: it supplies the benchmark for most
reported performance, and
its demographic narrowness, predominantly non-Hispanic white, highly educated,
and comorbidity-screened, bounds what those numbers can be taken to mean. The
following three sections treat each domain in turn, grouping work thematically
to enable comparison rather than presenting it chronologically.

\begin{table}[!t]
\caption{Distribution of the Primary Studies Across the Three Methodological Domains}
\label{tab:summary}
\centering
\footnotesize
\setlength{\tabcolsep}{4pt}
\begin{tabular}{lcccc}
\toprule
\textbf{Domain} & \textbf{Non-DL} & \textbf{DL} &
\textbf{Primary} & \textbf{Secondary} \\
\midrule
Structural MRI       & 20 &  2 & 22 & 1 \\
Progression modeling & 11 &  2 & 13 & 2 \\
Predictive           &  6 & 30 & 36 & 0 \\
\midrule
\textbf{Total}       & \textbf{37} & \textbf{34} & \textbf{71} & \textbf{3} \\
\bottomrule
\end{tabular}

\vspace{3pt}
\parbox{\columnwidth}{\raggedright\footnotesize DL = deep learning. Non-DL and DL
columns sum to the primary-study count in each row. Secondary sources (two reviews
and one meta-analysis discussed within the three domains) are listed separately and
are not counted among the primary studies; reviews cited only as general context
are not tabulated.}
\end{table}

%% -----------------------------------------------------------------------
\begin{table*}[!t]
\caption{What Each Atrophy Quantification Paradigm Measures, and Where Each Fails}
\label{tab:methods_comparison}
\centering
\setlength{\tabcolsep}{4pt}
\newcommand{\rr}[1]{\raggedright\arraybackslash#1}
\begin{tabular}{>{\rr{}}p{2.2cm} >{\rr{}}p{3.4cm} >{\rr{}}p{3.5cm} >{\rr{}}p{4.2cm} >{\rr{}}p{3.4cm}}
\toprule
\textbf{Paradigm} & \textbf{Measured quantity} & \textbf{Principal strength} &
\textbf{Principal failure mode} & \textbf{Best-suited use} \\
\midrule
TBM & Local volume change from Jacobian determinants of the deformation field
    & Spatially resolved atrophy maps at voxel resolution
    & Asymmetric registration inflates estimates unless inverse consistency is enforced~\cite{hua2011}
    & Regional atrophy mapping; trial power estimation \\[3pt]
VBM & Gray matter density or volume, voxel-wise
    & Whole-brain coverage without predefined regions of interest
    & Sensitive to segmentation, smoothing, and normalization choices; reliability varies by diagnostic group~\cite{takao2021}
    & Group-level longitudinal comparison \\[3pt]
BSI & Tissue volume displaced across a tissue boundary between aligned scans
    & Robust, reproducible whole-brain and ventricular atrophy rates
    & Limited spatial specificity; requires tissue-specific intensity normalization in multisite data~\cite{leung2010}
    & Clinical trial endpoints; atrophy-rate estimation \\[3pt]
Cortical thickness & Thinning of the cortical mantle
    & Direct sensitivity to the cortical signature of AD
    & Pipeline- and software-version dependent; cross-sectional processing inflates variability~\cite{tustison2019}
    & Tracking cortical AD patterns \\[3pt]
DeepAtrophy, RDA & DeepAtrophy: learned temporal-change proxy, not a direct tissue-volume estimate. RDA: deformation-derived volume change in learned shrinkage and expansion regions
    & Captures distributed, nonlinear change without predefined boundaries~\cite{deepatrophy2021,rda2024}
    & No validation against histopathological reference; anatomical plausibility shown only against conventional morphometry
    & Discovery; prognostic research \\
\bottomrule
\end{tabular}
\end{table*}

\section{Domain 1: Structural MRI Measurement and Atrophy}
\label{sec:domain1}

Domain~1 is the most mature of the three traditions, and the only one whose
outputs, such as whole-brain and hippocampal atrophy rates, are established
enough to serve as trial endpoints. That status should be distinguished from
qualification as a surrogate efficacy endpoint for regulatory decision-making,
which no measure in this literature has obtained. That role rests on two decades of work on scan-rescan reproducibility and
registration bias, a level of validation the later traditions have rarely matched for their own
outputs. Table~\ref{tab:methods_comparison} sets out what each paradigm
measures and where each fails.

\subsection{Measurement Methods: TBM, VBM, and BSI}
\label{sec:domain1a}

Quantifying longitudinal brain change requires methods that are sensitive to
biologically meaningful atrophy and robust to noise from scanner drift,
repositioning error, and acquisition variability. Three families have achieved
widespread adoption: TBM for voxel-wise spatial localization, VBM for regional
volume quantification, and BSI for whole-brain boundary change measurement. This subsection covers eleven non-deep-learning and two deep learning contributions.

\subsubsection{Tensor-Based Morphometry}

TBM registers serial MRI scans to a common reference and analyzes the Jacobian
determinants of the resulting deformation fields to map local volume change. Leow
\textit{et al.}~\cite{leow2006} evaluated TBM stability in 17 healthy older adults
scanned two weeks apart, quantifying scan-rescan variability and artifactual drift
under candidate ADNI MRI protocols.

Building on this, Hua \textit{et al.}\ proposed a series of methodological
refinements. In 515 ADNI subjects, their 2009 study~\cite{hua2009} showed that a TBM measure
summarized in a statistically defined region of interest needs far fewer
participants than clinical scores to detect a hypothetical 25\% slowing of
atrophy: 48 AD and 88 MCI subjects for 80\% power, against 408 and 796 for the
Clinical Dementia Rating Sum of Boxes. In a separate analysis of 1309 scans~\cite{hua2010}, extending follow-up from six to twelve months reduced the required
sample from 80 to 46 in AD and from 106 to 79 in MCI. A systematic bias then
emerged: asymmetric registration when a single scan serves as template inflates
atrophy estimates. Hua \textit{et al.}~\cite{hua2011} showed that enforcing
inverse consistency in registration reduces this offset from 1.4\% to 0.28\%. An
unbiased multi-time-point extension~\cite{hua2013} further improved robustness and
reduced sample size requirements for multicenter trials.

\subsubsection{Voxel-Based Morphometry}

VBM segments brain tissue into gray matter, white matter, and cerebrospinal fluid (CSF), then performs
voxel-wise comparisons across time points. Its longitudinal application requires
within-subject alignment to separate true atrophy from classification differences.
Takao \textit{et al.}~\cite{takao2021} evaluated this in ADNI, comparing
conventional and accelerated MRI sequences. They found good-to-excellent
within-subject reproducibility of gray matter volume change (mean intraclass correlation coefficient
of 0.72),
but with variability across disease groups: MCI patients showed higher reliability
than healthy elderly or AD patients.

\subsubsection{Boundary Shift Integral}

The BSI computes the volume of tissue lost across a specified anatomical boundary
between two aligned scans. Fox \textit{et al.}~\cite{fox1999correlation} showed that the rate of global
cerebral volume loss correlates strongly with the rate of decline on the Mini-Mental State Examination
(MMSE) ($r = 0.80$). The same group then used serial registered MRI to derive the power
and sample-size estimates that made whole-brain atrophy usable as a clinical
trial outcome~\cite{fox2000}. Jack \textit{et al.}~\cite{jack2004}
compared hippocampal, entorhinal, whole-brain, and ventricular atrophy rates,
finding all four higher in clinical progressors and, with one exception, similar in
their correlation with clinical decline; trial sample sizes in MCI were an order of
magnitude smaller than for cognitive measures.

Leung \textit{et al.}\ then addressed two practical limitations. They first showed~\cite{leung2010} that tissue-specific intensity normalization (rather than
global normalization) substantially improves reliability in multisite ADNI data.
They then extended~\cite{leung2012} the BSI to a consistent multi-time-point
formulation that processes all available scans simultaneously, avoiding the
inconsistencies produced by independent pairwise registrations. Together, these refinements made the BSI practical for large multicenter trials.

\subsubsection{Deep Learning Approaches to Atrophy Measurement}

These methods use temporal inference to learn progression-sensitive signals.
DeepAtrophy~\cite{deepatrophy2021} trains on temporal ordering and time-interval
prediction between hippocampal MRI patch pairs, using this as a proxy for learning
atrophy-related differences without manual measurement. The Regional Deep Atrophy
(RDA) framework~\cite{rda2024} extended temporal inference to the medial temporal lobe (MTL), combining a
deformable-registration network with attention to highlight regions where longitudinal
change contributes to temporal inference, and deriving volume change in those
regions from the deformation field. RDA outputs are anatomically interpretable and
consistent with hippocampal and cortical atrophy patterns from conventional
morphometry, while providing complementary information in other MTL subfields.

\begin{figure*}[!t]
\centering
\includegraphics[width=\textwidth]{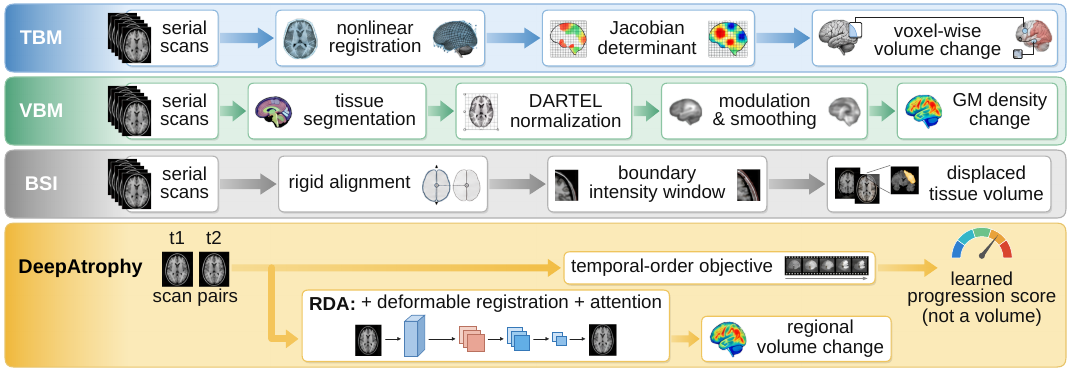}
\caption{Swim-lane comparison of four structural MRI atrophy quantification paradigms. Tensor-based morphometry (TBM) derives atrophy from Jacobian determinants of nonlinear deformation fields; voxel-based morphometry (VBM) quantifies gray matter density, or volume after modulation, following diffeomorphic normalization (DARTEL); the boundary shift integral (BSI) measures tissue displaced across boundaries between aligned scans. The neural lane depicts DeepAtrophy, whose output is the learned progression score at the end of the lane; the lower branch shows Regional Deep Atrophy (RDA), which adds deformable registration and attention and outputs regional volume change (Table~\ref{tab:methods_comparison}).}
\label{fig:atrophy_paradigms}
\end{figure*}

Classical and deep learning methods answer different questions: TBM and BSI offer physically interpretable, standardized measurements
for trial endpoints, while DeepAtrophy and RDA provide data-driven localization
independent of predefined anatomical boundaries.
Fig.~\ref{fig:atrophy_paradigms} contrasts the computational pathways: classical
methods quantify geometric change explicitly; DeepAtrophy learns a temporal-change
proxy, whereas RDA combines registration with learned attention to derive regional
volume change. Supplementary Table~S3 details each study in this subcategory.

\subsection{Atrophy Trajectories and Regional Studies}
\label{sec:domain1b}

A complementary literature characterizes the spatial and temporal patterns of
atrophy across the AD spectrum, establishing the empirical atlas that motivates
the progression and predictive modeling work in later domains.

Hippocampal atrophy has been the primary focus as an early AD biomarker.
Fox \textit{et al.}~\cite{fox1996} provided early longitudinal evidence that
measurable hippocampal volume loss begins before clinical symptom onset in
people at genetic risk of familial AD. Jack \textit{et al.}~\cite{jack2000}
characterized hippocampal atrophy rates across diagnostic groups, showing that the
rate in AD is approximately twice that in age-matched controls, with MCI patients
at intermediate rates. A meta-analysis by Barnes \textit{et al.}~\cite{barnes2009}
synthesized estimates across studies, establishing normative values and quantifying
between-study heterogeneity attributable to segmentation protocol and inter-scan
interval differences.

Familial AD cohorts provide particularly informative longitudinal data because
mutation status allows years to expected symptom onset to be estimated, although
not known exactly for each individual. Ridha \textit{et al.}~\cite{ridha2006} tracked nine mutation carriers across 41 serial scans (three to
eight per patient), demonstrating that atrophy accelerates with advancing
clinical stage from the presymptomatic period onward. Fox \textit{et al.}~\cite{fox2001voxel}
used voxel-compression mapping to localize presymptomatic atrophy to the medial
temporal lobe, posterior cingulate, and temporoparietal cortex in four mutation
carriers followed for five to eight years.
Thompson \textit{et al.}~\cite{thompson2003} mapped a spreading wave of gray
matter loss from temporal and limbic cortices to frontal and occipital regions
over two years, asymmetric (left $>$ right) and correlated with cognitive decline
($p < 0.0006$).

Two studies characterized differential signatures across dementia types. Mak
\textit{et al.}~\cite{mak2015} found that AD exhibited significantly faster global
and regional atrophy than dementia with Lewy bodies (DLB), with accelerated rates
in temporal, frontal, parietal, and periventricular regions; DLB atrophy rates were
comparable to those of healthy controls. Whole-brain volume change can therefore help
differentiate DLB from AD but is a poor progression marker within DLB. Du
\textit{et al.}~\cite{du2007} compared AD with frontotemporal dementia (FTD) in a
cross-sectional analysis of regional cortical thickness, showing that the two
diseases thin distinct cortical territories: AD predominantly temporoparietal,
FTD predominantly frontal and anterior temporal. Because its design is
cross-sectional, we cite it for regional-pattern context but do not count it among
the primary studies, applying the same rule used for the FreeSurfer longitudinal
stream~\cite{reuter2012}.

One lesson from this work carries furthest: regional atrophy patterns separate
dementia types~\cite{mak2015,du2007}. The spatial pattern of change, not only its
magnitude, carries diagnostic information, and models that reduce atrophy to a
single number discard it. Supplementary Table~S4 gives the cohort and focus
region of each trajectory study.

\subsection{Cortical Thickness: Longitudinal Approaches}
\label{sec:domain1c}

Cortical thickness captures thinning of the cortical mantle rather than volume
loss, providing complementary atrophy information. The
FreeSurfer longitudinal stream~\cite{reuter2012} is a widely adopted pipeline in AD research, processing all time points jointly through a
within-subject template to reduce bias. On test-retest data, its
authors estimated that longitudinal processing needs less than half the sample
size of cross-sectional processing for the same power, and under 40\% in most
subcortical regions.

Three studies advanced longitudinal cortical thickness analysis. Tustison
\textit{et al.}~\cite{tustison2019} systematically compared longitudinal and
cross-sectional cortical thickness pipelines in ADNI, confirming that longitudinal
pipelines substantially reduce test-retest variability and improve biomarker
sensitivity. Iannopollo and Garcia~\cite{iannopollo2021} applied anatomically constrained Multimodal Surface Matching (aMSM), a
registration tool developed for tracking cortical growth, to the measurement of
atrophy, capturing surface area loss alongside cortical thinning. Surface area
maps proved more consistent across scanner field strengths (1.5 vs.\ 3.0~T), and
comparison with the FreeSurfer longitudinal pipeline suggested more robust
detection of atrophy in earlier disease stages and at smaller sample sizes. Li \textit{et al.}~\cite{li2012cortical}
combined static thickness, thinning rates, and network features built from
correlated regional thickness change; together these separated AD from controls
with 96.1\% accuracy and detected 81.7\% of MCI converters six months before
conversion. The same network-level idea reappears a decade later in the graph
neural networks of Section~\ref{sec:domain3h}. Supplementary Table~S5 lists the
cortical thickness studies.

\begin{figure*}[!t]
\centering
\includegraphics[width=\textwidth]{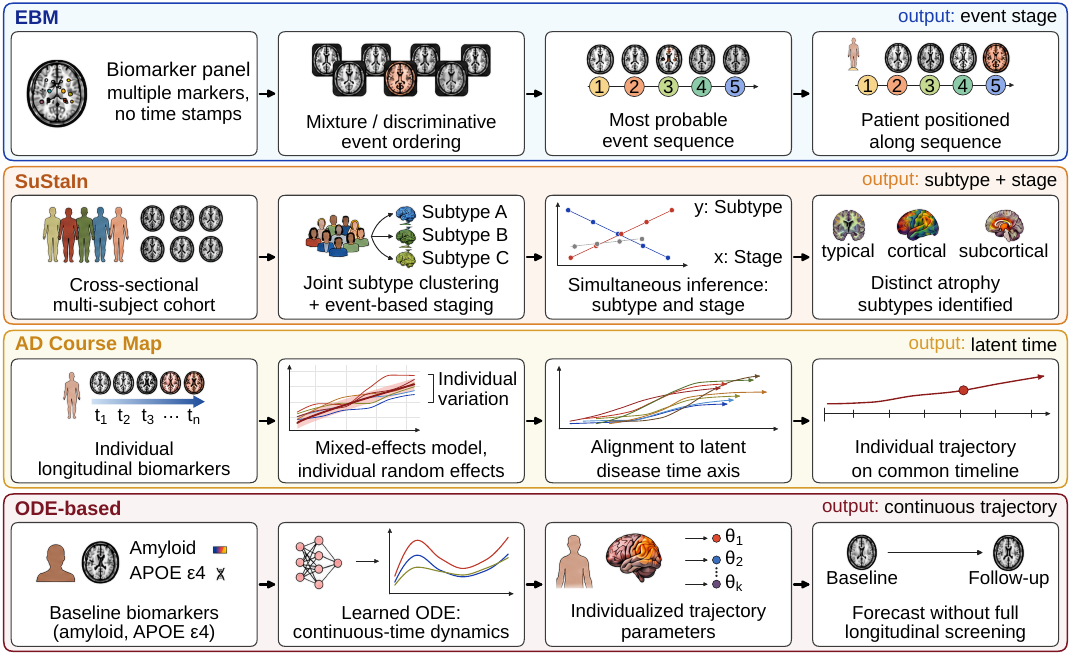}
\caption{Four disease progression modeling paradigms. \textbf{EBM} (event-based
model) infers a discrete event sequence from untimed biomarker panels.
\textbf{SuStaIn} (Subtype and Stage Inference) jointly infers stage and a
model-derived atrophy subtype from cross-sectional data. \textbf{AD Course Map}
aligns individual biomarker trajectories on a common latent time axis with a
mixed-effects model. The \textbf{ODE-based} lane depicts DISCLOSE, in which a
multilayer perceptron maps baseline amyloid and apolipoprotein E (APOE)~$\varepsilon$4 to the
parameters of an individualized ordinary differential equation (ODE).}
\label{fig:progression_models}
\end{figure*}

%% -----------------------------------------------------------------------
\section{Domain 2: Disease Progression Modeling}
\label{sec:domain2}

Domain~2 contains the conceptual advance we regard as most consequential for the
field. Where Domain~1 quantifies atrophy between pairs of time points, Domain~2 infers an ordering, stage, subtype, or time-resolved trajectory across the
continuum, agnostic to the categorical labels of cognitively normal (CN), MCI, and AD that reflect clinical
thresholds rather than biological state. These outputs are not interchangeable: an
event-based stage is ordinal and need not correspond to elapsed time, and
natural-history prediction alone does not identify an individual treatment effect. The motivation is that two
patients sharing a label may occupy very different positions along the underlying
trajectory, while two patients with different labels may be closer than their
assignments suggest. By inferring a latent disease time, these models reframe the
analytic unit from \emph{diagnostic group} to \emph{trajectory position}, which is a prerequisite for early identification and for individualized
treatment-effect estimation. We argue below that Domain~3 has largely failed to
absorb this insight, and that the failure is the clearest instance of the
fragmentation described in Section~\ref{sec:introduction}.

\subsection{Statistical and Event-Based Models}
\label{sec:domain2a}

Fig.~\ref{fig:progression_models} sets the four main paradigms side by side; all
four infer a latent position rather than assign a label. They differ mainly in
whether that
position is a discrete event stage, a subtype-and-stage pair, a point on a
continuous time axis, or the solution of a learned differential equation.

The 11 non-deep-learning progression models reviewed here span probabilistic event ordering,
continuous trajectory modeling, and clustering-based subtyping.

\subsubsection{Event-Based and Timeline Models}

Fonteijn \textit{et al.}~\cite{fonteijn2012} introduced the event-based model
(EBM) in the context of familial AD and Huntington's disease. The EBM treats
disease progression as a sequence of discrete biomarker abnormality events,
inferring their most probable ordering via a mixture model without requiring
explicit time stamps. Each patient can be positioned along this sequence according
to which events have occurred. Venkatraghavan \textit{et al.}~\cite{venkatraghavan2019} replaced the generative mixture model with a
discriminative classifier, improving robustness to noisy measurements and
introducing relative distances between events to estimate a continuous progression
timeline. The Temporal EBM (TEBM)~\cite{wijeratne2023} further incorporated hidden
Markov model dynamics, enabling explicit inference of the time patients spend in
each disease stage, which matters for trial design. A related contribution by
Bilgel and Jedynak~\cite{bilgel2019} formulated a continuous-time quantitative
template of biomarker trajectories, yielding probabilistic time-to-dementia
estimates for individual patients.

\subsubsection{Continuous-Trajectory and ODE Models}

The AD Course Map framework~\cite{adcoursemap2021,adcoursemap2023} provides the
most comprehensive continuous trajectory model in the corpus. It employs a
mixed-effects model with individual random effects to align longitudinal
trajectories to a latent disease time axis, treating personal disease time as a
latent variable to be inferred. Maheux \textit{et al.}~\cite{adcoursemap2023}
extended this to individual forecasting. Trained on 866 amyloid-positive ADNI
participants, the model was evaluated retrospectively on 3,821 others from ADNI and four
external cohorts on four continents, including the Australian Imaging, Biomarker and
Lifestyle study (AIBL). It reported 38--50\% sample size reductions for clinical trial
prognostic enrichment.
This is among the most extensively evaluated studies we reviewed, though its design is
retrospective multi-cohort evaluation rather than prospective clinical evaluation.
In the one cross-cohort benchmark we identified, the AD Course Map was highly
competitive for predicting MMSE and ventricular volume but performed poorly for
clinical diagnosis~\cite{zhang2025crossdataset}.

Jedynak \textit{et al.}~\cite{jedynak2012} proposed a scalar disease progression
score framework mapping each biomarker to a normalized abnormality scale via
a nonlinear sigmoid function. Guerrero \textit{et al.}~\cite{guerrero2016}
instantiated subject-specific longitudinal trajectories via linear mixed-effects modeling,
substantially improving time-to-conversion estimation for MCI subjects on ADNI.
Related formulations fitted to non-imaging data share this machinery: an ODE model of cerebrospinal fluid and cognitive trajectories~\cite{bossa2023}, and a pharmacometric model of Clinical Dementia Rating Sum of Boxes
(CDR-SB) scores with an estimated disease onset time~\cite{jamalian2023}. Neither
takes structural MRI as input, so we treat both as adjacent context.

\subsubsection{Subtyping and Heterogeneity}

A fundamental limitation of single-trajectory models is the assumption of a
homogeneous disease course. Subtype and Stage Inference (SuStaIn)~\cite{young2018sustain} addressed this by
simultaneously inferring disease subtypes and staging patients within each subtype.
Applied to cross-sectional regional MRI volumes from ADNI, SuStaIn identified three
atrophy subtypes (typical, cortical, subcortical), each with its own sequence of
regional atrophy. Ordinal SuStaIn~\cite{ordinal2021} generalized the framework to ordinal data,
demonstrated on clinical rating scales rather than MRI. Poulakis \textit{et al.}~\cite{poulakis2022} applied Bayesian longitudinal clustering to amyloid-positive AD
patients from four cohorts on four continents. They derived five distinct atrophy
patterns in a discovery set of 320, assessed them in a separate validation set
of 571, and found that the patterns differed in rates of cognitive decline. Oxtoby \textit{et al.}~\cite{oxtoby2018}
applied event-based and differential-equation models to dominantly inherited AD,
estimating biomarker sequences without relying on familial estimates of years to
symptom onset.

The cited studies identify multiple model-dependent atrophy subtypes with differing
clinical associations. Their number and stability depend on cohort composition and
modeling choices, so these findings motivate subtype-aware prediction without
establishing a fixed set of biological trajectories. Domain~3 predictive models, with few exceptions, do not model subtype
heterogeneity. Supplementary Table~S6 sets out the method and contribution of
each model in this subcategory.

\subsection{Deep Learning Progression Models}
\label{sec:domain2b}

Two deep learning studies explicitly frame their contribution as progression
modeling: their primary output is a continuous disease state or trajectory rather
than a diagnostic label. Jeong \textit{et al.}~\cite{jeong2025} incorporated
monotonicity constraints into a geometric deep learning trajectory model, encoding
the biological prior that decline is unidirectional, which improved trajectory
smoothness and predictive accuracy over unconstrained baselines. DISCLOSE~\cite{disclose2025} uses a multilayer perceptron to map baseline amyloid-PET
uptake and apolipoprotein E (APOE)~$\varepsilon$4 allele count to an individualized
linear ODE over MRI-derived regional volumes, anchored to a population-level ODE, so
that a trajectory can be forecast without full longitudinal screening. It is a proof of concept: calibration, uncertainty estimates, and prospective
tests have not been reported. A related neural ODE, LNODE~\cite{lnode2025}, models amyloid-$\beta$ dynamics from PET-derived measurements;
because structural MRI enters only in preprocessing, we cite it as adjacent
methodology. Two review articles~\cite{young2024review,raket2020} provide complementary background. What unites the two included
studies is that each learns dynamics the statistical models specify in advance;
what separates them from Domain~3 is that they still model a trajectory rather than a label. Supplementary Table~S7 lists both
studies.

%% -----------------------------------------------------------------------
\section{Domain 3: Predictive Models for Early Detection and Conversion}
\label{sec:domain3}

Domain~3 is the largest tradition in our corpus, and its reported performance
sits furthest from demonstrated clinical value. We organize it by architectural family, but emphasize at the outset that what
separates these studies from clinical utility is evaluation design, not
architecture.

Domain~3 comprises 36 studies using structural MRI alone or with other data.
Their tasks include diagnostic classification, longitudinal tracking, clinical
prognosis, forecasting future anatomy~\cite{kim2021personalized,farki2025,jian2026},
and learning longitudinal representations~\cite{zhao2021ssl,ouyang2022ssl,ouyang2022weak,thrasher2024,kaczmarek2026}. Deep learning dominates this domain: 30 of the 36 studies use neural architectures,
reflecting rapid growth from 2018 onward.

\subsection{Non-Deep-Learning: MCI-to-AD Conversion Prediction}
\label{sec:domain3a}

Four studies used conventional machine learning or statistical models: three
predict conversion from longitudinal atrophy measures, and one forecasts clinical
decline from baseline features. Ch\'{e}telat \textit{et al.}~\cite{chetelat2005} applied longitudinal VBM to
amnestic MCI and found that converters lost significantly more gray matter than
non-converters in the hippocampal area, posterior cingulate, precuneus, and
inferior and middle temporal gyri. Misra \textit{et al.}~\cite{misra2009} demonstrated that combining baseline and longitudinal
atrophy features outperforms baseline features alone, providing
early evidence that the rate of atrophy carries independent predictive information
beyond its absolute extent. Risacher \textit{et al.}~\cite{risacher2010} found
that hippocampal gray matter density change and entorhinal cortex thickness had
the highest effect sizes for distinguishing MCI converters from stable MCI, with
APOE~$\varepsilon$4 significantly modulating atrophy rates across groups.
Devanarayan \textit{et al.}~\cite{devanarayan2024} trained a gradient boosting
model on a clinical-trial cohort, using baseline clinical features and MRI
measures, to predict CDR-SB trajectories. Enriching trials on predicted 18-month change reduced
required sample sizes by 20--49\%.

The three earlier studies~\cite{chetelat2005,misra2009,risacher2010} established a
durable finding in Domain~3 well before deep learning entered the field: atrophy rate
carries information about conversion, and in Misra \textit{et al.}\ it added to baseline
features. Several deep learning studies in Sections~\ref{sec:domain3c}
and~\ref{sec:domain3e} report the same effect with larger models.

\subsection{Non-Deep-Learning: Brain Age as a Longitudinal Biomarker}
\label{sec:domain3b}

Brain age estimation predicts apparent brain age from MRI using a model trained on
healthy subjects; the gap between estimated and chronological age serves as a
measure of neurodegeneration. Taylor \textit{et al.}~\cite{taylor2022} modeled
the longitudinal trajectory of this gap in ADNI by multilevel regression over up to
eight years of follow-up. The gap increased linearly, but at a significantly faster
rate in MCI individuals who progressed to AD than in stable MCI or cognitively
normal groups, with the effect moderated by sex and APOE~$\varepsilon$4
carrier status. In a separate ADNI-1 3~T sample, Ly \textit{et al.}~\cite{ly2024} found higher
brain age in both MCI and AD than in healthy controls, but a faster rate of brain
aging only in MCI. 

Compared with the morphometric methods in Domain~1, brain age provides a
single scalar summary rather than a spatially resolved atrophy map, making it
more practical for population-level screening but less informative for targeted
regional analysis. The same compression makes brain age a candidate stratification variable for
trials, since a single interpretable number is easier to act on than a deformation
field. Supplementary Table~S8 covers both non-deep-learning subcategories.

\subsection{Deep Learning: Recurrent Architectures}
\label{sec:domain3c}

\begin{figure*}[!t]
\centering
\includegraphics[width=\textwidth]{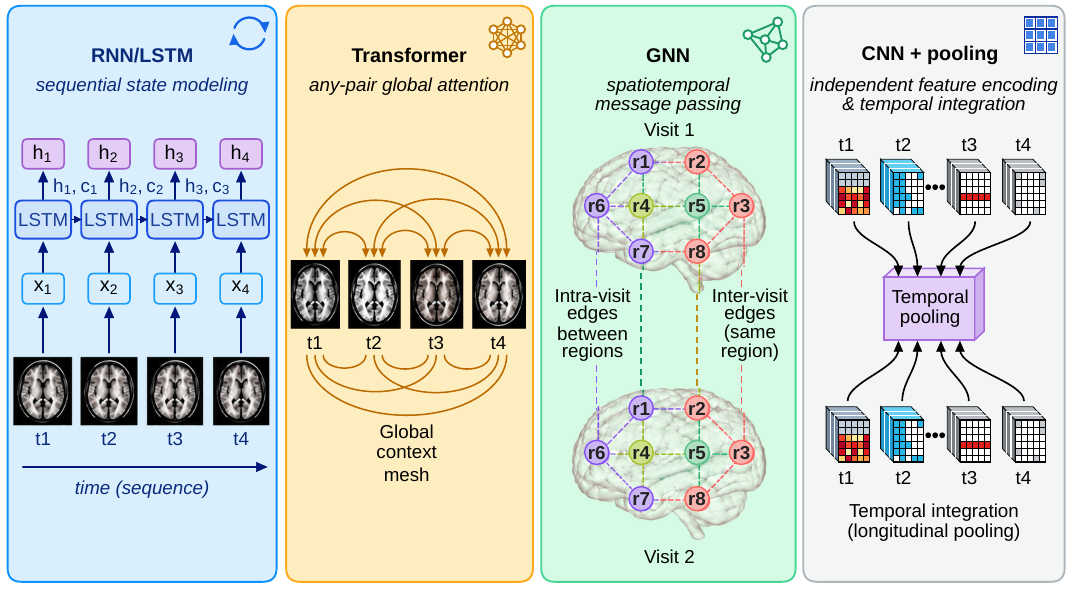}
\caption{Four neural architecture paradigms for longitudinal neuroimaging.
\textbf{RNN/LSTM} (recurrent neural network or long short-term memory) models
sequential states step by step. \textbf{Transformer}
applies any-pair attention across time points, capturing dependencies regardless
of temporal distance. \textbf{GNN} (graph neural network) passes messages across regional nodes; edges
link regions within a visit and the same region across visits. \textbf{CNN + pooling} (convolutional neural network) encodes each time point independently
before temporal integration.}
\label{fig:longitudinal_paradigms}
\end{figure*}

Fig.~\ref{fig:longitudinal_paradigms} shows how the four families handle time.
The studies also differ in input visits, tasks, and splits, which is one reason
their reported accuracies cannot be ranked. Recurrent neural networks (RNNs) and long short-term memory
networks (LSTMs) were among the first deep learning families applied to longitudinal MRI, owing to their
natural capacity to process ordered sequences of variable length. Three studies take different routes.

Cui and Liu~\cite{cui2019} proposed a joint convolutional neural network (CNN)
and RNN framework combining 3D CNNs
for spatial feature extraction with cascaded bidirectional gated recurrent unit (GRU) layers for temporal
modeling. The architecture handles variable-length and incomplete longitudinal
sequences, improving AD and MCI classification over single-scan baselines on ADNI.

Nguyen \textit{et al.}~\cite{nguyen2020} used a minimal recurrent network
(minimalRNN), which has fewer parameters than an LSTM and is less prone to
overfitting, to forecast clinical diagnosis, the Alzheimer's Disease Assessment Scale--Cognitive Subscale (ADAS-Cog13), and ventricular volume
from 23 longitudinal variables (MRI, PET, CSF, neuropsychological), filling
missing values with the model's own predictions.
Jomeiri \textit{et al.}~\cite{jomeiri2024} combined DenseNet with a bidirectional LSTM (BiLSTM) in a hybrid
framework, where DenseNet extracts spatial features from individual scans and
the BiLSTM models temporal progression across serial MRI; this approach
improved AD prediction over single-time-point and standard longitudinal
baselines. The three share recurrence over visits but differ in input: Cui and Liu and
Jomeiri \textit{et al.}\ learn image features with a CNN at each visit, whereas
Nguyen \textit{et al.}\ use derived tabular measures and no image encoder.

\subsection{Deep Learning: Transformer Architectures}
\label{sec:domain3d}

Self-attention captures dependencies between any pair of time points regardless
of temporal distance, making transformers a natural fit for longitudinal MRI. LongFormer~\cite{chen2024longformer} pairs current structural MRI scans
with prior scans via pre-computed deformation fields, reporting AD vs.\ CN classification above both cross-sectional and LSTM-based baselines; it also reports separate subject-level splits within the Open Access Series of Imaging Studies
(OASIS) and AIBL. Moghaddami
\textit{et al.}~\cite{transformer2025} applied a transformer to predict AD
progression stage at the next clinical visit from longitudinal visit-sequence
features. Unlike LongFormer, which processes raw MRI with deformation-derived
changes, Moghaddami \textit{et al.}\ operate on visit-level tabular feature vectors and
report strong performance despite missing visits and missing features. The comparison suggests that
robustness to missing visits depends on how elapsed time and missingness are
represented, not on the attention mechanism alone. Architectural detail for both families appears in
Supplementary Table~S9.

\subsection{Deep Learning: Convolutional Architectures}
\label{sec:domain3e}

Five studies adapted CNN architectures to the longitudinal setting. Ouyang
\textit{et al.}~\cite{ouyang2021pooling} introduced longitudinal pooling layers
aggregating CNN features across time points, with a temporal consistency loss
penalizing implausible reversals in diagnostic confidence. This achieved 90.4\%
balanced accuracy, computed across MRI visits, for CN vs.\ AD on ADNI ($N = 404$), with
saliency maps highlighting
the hippocampus and ventricles. Pan \textit{et al.}~\cite{pan2023} trained and
validated an ensemble 3D-CNN on each ADNI participant's first structural MRI scan,
tested classification on OASIS, and then applied the network to serial scans to
track regional pathological progression scores (P-scores) over time, comparing
the resulting regional sequences with Braak staging. Feng \textit{et al.}~\cite{feng2022} trained a 3D-CNN to separate AD from control scans and, applying it to an ADNI
MCI cohort, found that its score outperformed established fluid and imaging
biomarkers for identifying prodromal AD.
Aghajanian \textit{et al.}~\cite{aghajanian2025} combined CNN embeddings with an
LSTM attention mechanism and radiomics descriptors; the deep learning model
performed strongly, but radiomics features did not further improve it, suggesting
limited complementary value in this setting. Ocasio and Duong~\cite{ocasio2021}
addressed three-year MCI-to-AD prediction, showing
that longitudinal input improves accuracy over baseline-only models.

Within this subcategory, reported gains accompany added time points and
irreversibility-encoding losses rather than deeper backbones, although only
within-paper ablations can attribute them causally. Supplementary Table~S10
records the strategy adopted by each of the five.

\subsection{Deep Learning: Self-Supervised and Representation Learning}
\label{sec:domain3f}

The scarcity of labeled longitudinal MRI, combined with the richness of unlabeled
serial scan pairs, has motivated self-supervised learning (SSL) pretraining
tailored to the longitudinal setting. Five studies explore how temporal structure
can serve as a supervisory signal without manual annotation.

Zhao \textit{et al.}~\cite{zhao2021ssl} introduced longitudinal SSL (LSSL),
disentangling brain age from MRI representations by aligning subject-specific
representation changes to a common developmental direction via cosine loss.
Ouyang \textit{et al.}~\cite{ouyang2022ssl} extended this to neighborhood
embedding learning, encoding temporal proximity as a geometric constraint: scans
acquired close in time are encouraged to be adjacent in embedding space. Ouyang
\textit{et al.}~\cite{ouyang2022weak} subsequently used weak supervision (binary
normal/diseased labels) to disentangle normal aging from disease-specific
deviation, improving generalization across datasets. Thrasher
\textit{et al.}~\cite{thrasher2024} proposed TE-SSL, incorporating inter-scan
time interval and event status (conversion vs.\ stable) as auxiliary supervisory
signals, making pretraining explicitly longitudinally aware. Kaczmarek \textit{et
al.}~\cite{kaczmarek2026} proposed SSL-AD, using temporal order prediction with
contrastive learning pretrained on 3,161 patients; a single pretrained model can
be fine-tuned for diagnosis classification, conversion detection, and future
conversion prediction with limited labeled data.

The five differ in which signal supervises pretraining: LSSL and neighborhood
embedding encode an aging direction, weakly supervised disentanglement adds diagnostic
labels, SSL-AD uses temporal order, and only TE-SSL adds inter-scan interval and event
status, which suits it to conversion prediction.

A parallel effort builds general-purpose foundation models for brain MRI at a scale beyond the AD-specific studies reviewed here~\cite{khan2025foundation,li2025agi}.
BrainIAC~\cite{tak2026brainiac},
pretrained with contrastive self-supervision on 32,015 brain MRI scans and
evaluated on downstream tasks including brain-age estimation, MCI classification, and brain-tumor survival prediction, is the clearest example. The two efforts have
developed separately. The AD-specific work reviewed
above establishes that temporal ordering, inter-scan interval, and event status
are informative supervisory signals; foundation models such as BrainIAC are pretrained on individual scans and do not use
those signals. Whether large-scale pretraining
compensates for that loss, or whether a longitudinally pretrained foundation
model would dominate both, is to our knowledge untested and is among the more
tractable open questions in this area. The pretraining objective of each
approach is listed in Supplementary Table~S11.

\subsection{Deep Learning: Generative Models and Future Brain Prediction}
\label{sec:domain3g}

Generative models synthesize plausible future brain images, providing both a data
augmentation tool and a test of whether a model has learned biologically coherent
aging. Kim \textit{et al.}~\cite{kim2021personalized} modeled longitudinal brain MR
images using a personalized memory module updated online to predict future
progression. Farki \textit{et al.}~\cite{farki2025} compared five architectures (UNet,
U$^2$-Net, UNETR, a time-embedding UNet, and an ODE-UNet) for predicting a
participant's 24-month follow-up MRI from a single baseline scan, training on ADNI and testing on AIBL, where 18-month scans were extrapolated to the
24-month horizon. Jian \textit{et al.}~\cite{jian2026} combined temporal
conditioning with deformable image registration in TimeFlow, representing
neuroanatomy as a continuous function of age and enabling nonlinear future-state
extrapolation; trained on ADNI, it was also evaluated zero-shot on 11 OASIS
participants.

Evaluation in this subcategory centers on image fidelity, with one partial
exception: TimeFlow also separates neurodegenerative trajectories from normal
aging without segmentation~\cite{jian2026}. Image fidelity alone is not evidence
of biologically valid progression: a
model can synthesize a convincing future scan while encoding the wrong
trajectory, and only downstream predictive utility distinguishes the two.

\subsection{Deep Learning: Graph Neural Networks}
\label{sec:domain3h}

Graph neural networks (GNNs) represent the brain as a network of regions and
connections, suiting them to spatiotemporal atrophy patterns. Three studies applied temporal GNN
architectures to longitudinal MRI. Kim \textit{et al.}~\cite{kim2021gnn} proposed
an interpretable temporal GNN that embeds prior knowledge of structural brain
connectivity into the graph, with evolving regional node features tracking AD
progression. GNNExplainer identifies predictive nodes and features, providing
regional interpretability. Wei \textit{et al.}~\cite{wei2023} modeled healthy aging trajectories
generatively and used an RNN to capture each individual's deviation from them,
which then served as a conversion biomarker. Hassan \textit{et al.}~\cite{hassan2025} presented MAGNET-AD, simultaneously predicting the preclinical Alzheimer's cognitive composite (PACC)
score and
time-to-conversion in a preclinical population, with attention attribution over
brain regions and time points. Kim \textit{et al.}\ give the most explicit regional
explanations, and MAGNET-AD alone targets a preclinical population with a
continuous cognitive outcome (Supplementary Table~S12).

\subsection{Deep Learning: Survival Analysis and Time-to-Event Prediction}
\label{sec:domain3i}

Framing MCI-to-AD prediction as time-to-event accommodates variable follow-up and
right censoring. Five studies developed deep survival
architectures for this purpose. Li \textit{et al.}~\cite{li2019survival} combined
a 3D CNN pretrained as an AD/CN classifier with Cox regression regularized by the least absolute shrinkage and selection
operator,
showing that deep hippocampal features outperform hand-crafted measures for
time-to-dementia prediction. Nakagawa \textit{et al.}~\cite{nakagawa2020} applied a
Weibull-parameterized deep survival network to atlas-derived regional gray matter
volumes rather than to images directly, reaching a maximum concordance index of 0.835 in a combined MCI and cognitively
normal sample, above a standard Cox model. 

Mirabnahrazam \textit{et al.}~\cite{mirabnahrazam2023}
combined MRI with genetic data and a cognitive, demographic, and CSF feature block
in a multimodal survival framework. The cognitive, demographic, and CSF block contributed most, and adding imaging or genetics to it performed no better than that block alone. Dai
\textit{et al.}~\cite{dai2025} introduced a regression-based model that directly predicts
time to progression using a pairwise temporal difference matching loss, capturing
trajectory information without explicit rate-feature computation. Zhang \textit{et al.}~\cite{zhang2026} applied the time-dependent Cox survival neural network
(tdCoxSNN) of Zeng \textit{et al.}~\cite{zeng2025tdcoxsnn}, originally developed
for macular degeneration, to MCI progression, integrating neuropsychological,
MRI, demographic, and APOE~$\varepsilon$4 features; a functional scale, the
Functional Activities Questionnaire, was the most influential predictor.

Time-to-event framing suits this problem whenever follow-up varies, yet it is
the primary framing of only five of the 30 deep learning studies in this domain.
Fixed-horizon classification can also address a valid clinical question, provided
participants have adequate follow-up or censoring is handled explicitly; labeling
those lost before the horizon as stable creates bias. Of these five studies, Zhang
\textit{et al.}~\cite{zhang2026} report time-dependent Brier scores and Mirabnahrazam
\textit{et al.}~\cite{mirabnahrazam2023} an integrated Brier score; we did not
identify horizon-specific calibration diagnostics in any of them
(Section~\ref{sec:calibration}). The survival formulation adopted by each study
is given in Supplementary Table~S13.

\subsection{Deep Learning: Multimodal Longitudinal Forecasting}
\label{sec:domain3j}

Four studies foreground multimodal integration, combining structural MRI with
PET, CSF, genetic, and neuropsychological data.
Lee \textit{et al.}~\cite{lee2019multimodal} established an early ADNI benchmark
with a separate GRU for each modality, combining baseline MRI measures, demographics, and
longitudinal CSF and cognitive scores; the multimodal
longitudinal model outperformed single-modality and baseline-only models. Wang \textit{et al.}~\cite{wang2024} introduced DISFC, which fuses structural MRI, clinical assessments, and
single-nucleotide polymorphism data stepwise through an inter-modal outer-product
interaction module; its gains were largest for long-horizon prediction. Dao \textit{et al.}~\cite{dao2025} used a Product-of-Experts approach to merge
latent Gaussian representations of available modalities, with auxiliary LSTM
forget gate optimization to improve longitudinal
information retention. Ren \textit{et al.}~\cite{ren2026} reported that
predicting disease progression and clinical subtype jointly benefited both tasks.

Across these four studies, adding modalities improved reported performance within
each paper. What remains unresolved, and what
we return to in Section~\ref{sec:discussion}, is timing: the fusion strategies we examined treat modalities that evolve on different timescales as though they were synchronous
(Supplementary Table~S14). Domain~2 handles time differently: the AD Course Map~\cite{adcoursemap2021}
gives each biomarker its own trajectory on a shared disease time axis, a treatment
of time these fusion models have not adopted.

%% -----------------------------------------------------------------------
\section{Discussion}
\label{sec:discussion}

This section summarizes the findings, traces how they arose, and assesses what
the evidence can support clinically.

\subsection{Summary of Key Technical Findings}

Three findings orient what follows. In Domain~1, TBM, VBM, and BSI remain the established standard for quantifying longitudinal atrophy~\cite{leow2006,hua2013,leung2012}, while the deep learning alternatives~\cite{deepatrophy2021,rda2024} offer complementary data-driven localization whose
clinical adoption is limited by the absence of validation against
histopathological reference. In Domain~2, the move from event-based models~\cite{fonteijn2012} through continuous trajectories~\cite{adcoursemap2021,adcoursemap2023} to individualized
ODE models~\cite{disclose2025} tracks a shift toward personalized, time-resolved
staging, and data-driven subtyping~\cite{young2018sustain,poulakis2022}
establishes a heterogeneity that Domain~3 has rarely absorbed. In Domain~3, deep
learning dominates the work we reviewed; Supplementary Table~S15 gives the distribution of these studies by family and task. We draw no
performance ranking:
the underlying studies use different ADNI subsets, endpoints, and metrics, and a
42-study meta-analysis found no significant difference between the architectural families this literature
most often contrasts~\cite{kiani2026}, which does not by itself establish their
equivalence.

\subsection{Methodological Evolution Across Three Decades}
\label{sec:methodological_evolution}

The order in which these findings arrived explains much of the field's present
shape. Each phase was defined less by
its dominant method than by the limitation that method exposed, and each
limitation motivated the next phase.

Foundational work through the mid-2000s established that serial MRI could
measure change at all, defined the canonical morphometric methods, and showed
that atrophy precedes symptoms. Its constraint was statistical power, which
motivated both whole-brain integration and the push for standardized cohorts.
ADNI, from 2004, supplied those cohorts and enabled probabilistic staging,
which reframed analysis from group comparison to position on a continuum; its
constraint was the assumption of one homogeneous trajectory, which subtyping
then challenged. Deep learning arrived in the mid-2010s, often used two time points, and seldom left
ADNI, making labeled-data scarcity the binding constraint. The current phase
answers that with self-supervision, generative modeling, ODE-based models, and graph architectures, unified by the practice of encoding
biological priors as inductive bias. Supplementary Table~S16 maps the corpus to
these four eras.

The emerging constraint is no longer methodological. Because the field has accumulated
architectures faster than evidence, its binding limitation is now
evaluation: external cohorts, calibrated risks, and prospective testing.

\subsection{Cross-Cutting Technical Themes}

Three issues cut across eras and domains.

\subsubsection{Measurement and Learning Answer Different Questions}

Section~\ref{sec:domain1a} sets out this division. It matters here because only
the classical outputs, such as Jacobian-based local volume change and annualized
atrophy rates, are comparable across studies when acquisition and processing are
matched, and so only they are standardized enough for trials; learned measures
remain tools for discovery.

\subsubsection{Available Longitudinal Depth Is Often Underused}

ADNI participants may have several visits, yet some Domain~3 studies use two time
points; LongFormer~\cite{chen2024longformer}, for example, pairs the current scan with
a single prior visit. Two scans support a rate of change but not the shape of the
trajectory. Multi-visit designs include visit-sequence transformers~\cite{transformer2025} and, in Domain~2, the TEBM~\cite{wijeratne2023}. Nguyen \textit{et al.}~\cite{nguyen2020}
evaluated a trained multimodal recurrent model with one to four input visits and
found similar performance with two to four visits. That test used tabular
variables. In an image-based model, adding follow-up scans or a downstream survival
model raised the concordance index from about 0.70 to 0.80--0.90~\cite{aghajanian2025}, but we did not identify a test of how MRI scan number and spacing within a fixed
observation window affect image-based models, an experiment that existing
multi-visit cohorts already allow.

\subsubsection{From Classification to Continuous Risk Estimation}

Early work focused on binary or three-class classification, while contemporary
studies increasingly adopt continuous outcomes: cognitive scores~\cite{nguyen2020},
time-to-conversion~\cite{mirabnahrazam2023,zhang2026}, and regional progression scores~\cite{pan2023}.

\subsection{Clinical Translation Readiness}

Among the studies we reviewed, the AD Course Map~\cite{adcoursemap2023} has one of the broadest
evaluations, across five cohorts on four continents, and that evaluation is
retrospective.
Serial MRI, meanwhile, is already embedded in clinical trial pipelines: the
lecanemab (CLARITY-AD)~\cite{vandyck2023} and donanemab (TRAILBLAZER-ALZ~2)~\cite{sims2023} trials both relied on serial MRI for amyloid-related imaging abnormality (ARIA) safety
monitoring. Their primary endpoints were clinical scales: change in CDR-SB at 18
months and in the integrated Alzheimer's Disease Rating Scale (iADRS) at 76 weeks,
respectively. ARIA monitoring, however, relies
on different sequences from those used for atrophy measurement.

Domain~3 stands in contrast. Most of its deep learning evaluations are
retrospective and centered on ADNI, a few also test their models in external
cohorts, and we identified none evaluated prospectively in routine clinical care
(Section~\ref{sec:prospective}). We therefore
argue that the bottleneck to clinical impact is not algorithmic performance but
prospective clinical evaluation, harmonization, and regulatory engagement, with selected
evaluation designs summarized in Supplementary Table~S2.

\subsubsection{Studies Reporting External Evaluation}
\label{sec:external_validation_closeup}

That assessment rests on a small evidentiary base. Few of the studies we reviewed
report evaluation beyond their primary training dataset, and those that do differ
in kind rather than degree. We distinguish five evaluation designs, which describe study characteristics rather
than a single quality ladder. \emph{Internal held-out testing} withholds
a split of the development dataset. \emph{Multi-cohort development} pools
several datasets before splitting. \emph{Within-dataset testing in additional cohorts} repeats development and
testing separately inside each new dataset. \emph{External-cohort evaluation} applies a model developed on one cohort, without
retraining, to a different cohort. \emph{Independent replication}
has a separate group reproduce the finding. These are not interchangeable, and none alone establishes performance in routine
clinical deployment.

The AD Course Map~\cite{adcoursemap2023} is among the most extensively evaluated,
with retrospective assessment of 4,687 participants across ADNI, AIBL, J-ADNI,
PharmaCog, and MEMENTO. Poulakis \textit{et al.}~\cite{poulakis2022} derive atrophy
subtypes in a discovery set and assess subtype assignment in a separate validation
set, together drawn from four cohorts. Several predictive studies also test beyond their development cohort. Li
\textit{et al.}~\cite{li2019survival} train a baseline hippocampal-MRI prognostic
model on ADNI-1 and test it on ADNI-GO/2 and AIBL (the latter only 40 MCI participants). Farki \textit{et al.}~\cite{farki2025} train MRI forecasting models on ADNI and evaluate them on AIBL, and
Jian \textit{et al.}~\cite{jian2026} report zero-shot image evaluation of an
ADNI-trained registration model in 11 OASIS participants.
Devanarayan \textit{et al.}~\cite{devanarayan2024} evaluate a model trained on a
clinical-trial cohort in two separate validation cohorts. Other designs are
narrower: subject-level splits within several datasets~\cite{chen2024longformer},
cross-task transfer after multi-dataset pretraining~\cite{kaczmarek2026}, and
transfer from AD-versus-control training to an MCI cohort within ADNI~\cite{feng2022}. The two brain-age studies~\cite{taylor2022,ly2024}
both use ADNI data, so they are related analyses of one cohort rather than
replications of a single model.

Three patterns emerge. First, evaluation beyond the development cohort appears across method families,
from progression models to survival, forecasting, and gradient-boosting predictors,
but remains uncommon among the recurrent and convolutional classifiers that
dominate Domain~3. Second, these external results are a selected sample: a group that validates
externally and publishes the result is disproportionately likely to have obtained a
favorable one.

A meta-analysis that also includes cross-sectional designs gives a less
favorable picture than individual reports do: across 42 deep learning studies
predicting MCI-to-AD conversion from structural MRI, it reports pooled sensitivity
0.76 (95\% CI 0.72--0.79) and specificity 0.79 (95\% CI 0.76--0.82)~\cite{kiani2026}. These pooled values are not directly comparable with isolated accuracy or area under the curve (AUC) figures and should not be read as a prospective estimate of routine clinical performance. Only
three of the 42 studies used fully independent external validation, and all were
retrospective; the authors reach the same conclusion we do about ADNI
over-reliance. Zhang \textit{et al.}~\cite{zhang2025crossdataset} compared five
ADNI-trained forecasting methods in AIBL, the Memory, Ageing and Cognition Centre
(MACC) cohort, and OASIS. How well these results extend to other MRI tasks and
clinical settings remains uncertain.

Third, we found no prospective evaluation of a longitudinal MRI model in a
deployed clinical workflow (Section~\ref{sec:prospective}). The bottleneck is therefore not the
availability of external cohorts, several of which are well established, but the practice of treating external-cohort evaluation as optional rather than
as a default.

\subsection{Evidence Quality: Reproducibility and Cost}

Two practical constraints shape what the evidence in this field can support, and
neither is usually discussed alongside accuracy.

\subsubsection{Reproducibility}
\label{sec:reproducibility}

A defining feature of this literature is the gap between methodological ambition
and reproducibility infrastructure. Code and pretrained weights are not consistently released, which limits independent
reproduction.

A further gap is easier to close: even where ADNI data are nominally
available, the subject-level train/validation/test partition is rarely documented to
the granularity required for replication, and a systematic review of CNN
classification studies found that more than half may have suffered from data
leakage~\cite{wen2020}. Two studies
reporting results on ``ADNI'' may use different subject subsets, follow-up
windows, and conversion definitions, and that difference alone can shift reported AUC. The cause is structural: data-access
controls in medical imaging impose constraints that general machine learning
research does not face. Section~\ref{sec:limitations_literature} proposes a
remedy.

\subsubsection{Computational Cost and Deployability}
\label{sec:computational_cost}

Whether a method can run where patients are depends on more than accuracy.
Deployment outside large academic centers typically means local hardware and no
patient-data egress, which favors compact or adapter-based models. Reported
parameter counts are not comparable across studies, since learnable adapter
parameters differ from total model size and neither measures inference cost on
defined hardware. Runtime and memory measurements are reported in some reviewed
studies, including TimeFlow~\cite{jian2026}, which compares per-subject runtime and
GPU memory against registration baselines. A defensible deployment-cost comparison
requires matched tasks, hardware, and preprocessing pipelines, with inference cost
reported separately from the number of trainable parameters.

\subsection{Limitations of the Reviewed Literature}
\label{sec:limitations_literature}

Six limitations recur across the corpus.

\subsubsection{Inconsistent Benchmarks Limit Comparison}

Deep learning studies show considerable variability in preprocessing pipelines,
data splits, follow-up horizons, and evaluation metrics. The same ADNI dataset is
partitioned differently across studies, making reported AUC values non-comparable
even within the same architectural family. The consequence is visible in
aggregate. Pooling 42 studies of MCI-to-AD conversion, a recent meta-analysis
found no statistically significant performance difference between
two-dimensional and three-dimensional models, between regional and whole-brain
inputs, or between transformer and convolutional architectures~\cite{kiani2026}. The null result has
two readings: either the architectural choices this literature debates do not
matter much for this task, or the evaluation protocols are too heterogeneous to
detect that they do. Both point to the same remedy, which would cost little and
is the coordination we consider most valuable: extending open evaluation
frameworks with fixed data splits for ADNI, AIBL, and OASIS~\cite{wen2020} to
longitudinal tasks, stratified by conversion status and follow-up interval.

\subsubsection{Irregular Sampling Is Rarely Modeled}

In real clinical data, patients miss visits, inter-visit intervals vary, and
modalities are acquired inconsistently. Many of the reviewed architectures assume complete, regularly spaced time series or use simple mean imputation.
Alternatives, including regression-based survival models with temporal
matching~\cite{dai2025},
continuous-time state-space models, and latent or individualized ODE
frameworks~\cite{lnode2025,disclose2025}, accommodate irregular sampling more directly. Broader
adoption of these approaches in the predictive modeling domain is a priority.

\begin{figure*}[!t]
\begin{outstandingquestions}
\small
\begin{itemize}[leftmargin=*,itemsep=3pt,topsep=2pt]
\item \textbf{Does scanner harmonization preserve biological signal?} Longitudinal harmonization has been evaluated for scanner-effect removal and
preservation of selected biological associations~\cite{beer2020}. Does it
preserve patient-specific atrophy rates and improve the transportability of a given
prognostic model in paired evaluations under identical splits?

\item \textbf{Can predictive models exploit subtype structure?} Progression models identify multiple model-dependent atrophy subtypes, yet the
predictive models we reviewed rarely condition on subtype. Would subtype-aware
architectures improve performance for atypical patients?

\item \textbf{How does performance change across cohorts for MRI prediction tasks beyond those already benchmarked?}
A few studies report external-cohort performance~\cite{li2019survival,farki2025,jian2026,devanarayan2024,adcoursemap2023}, and one
benchmark compares five ADNI-trained forecasting methods in three external cohorts~\cite{zhang2025crossdataset}.

\item \textbf{Are predicted risks calibrated enough to act on?} Discrimination dominates this literature, and calibration diagnostics are rarely
reported. Would horizon-specific calibration and decision-curve analysis change how
competing architectures compare?

\item \textbf{Should foundation models be pretrained longitudinally?} Temporal
ordering, inter-scan interval, and event status are informative supervisory signals
in the AD-specific studies we reviewed, yet foundation models such as BrainIAC are
pretrained on individual scans.
What would a longitudinally pretrained neuroimaging foundation model enable?

\item \textbf{Do attention maps correspond to pathology?} Pan \textit{et al.}~\cite{pan2023} compared regional scores with Braak staging at
group level, and Feng \textit{et al.}~\cite{feng2022} correlated a whole-brain score
with postmortem Braak stage. No reviewed study tests region-level attributions
against postmortem staging in the same individuals.

\item \textbf{What governance must precede individualized risk reporting?}
Models now assign personalized trajectories. If a predicted low-risk patient
converts within the forecast window, who bears responsibility, the clinician,
the developer, or the health system, and what standard of disclosure should a
probabilistic prognosis meet before it reaches a patient?
\end{itemize}
\end{outstandingquestions}
\end{figure*}

\subsubsection{Attribution Maps Lack Histopathologic Validation}

GNN and transformer models use attention weights to identify predictive brain
regions and time points. None of the longitudinal studies we reviewed tests region-level attributions
against postmortem staging in the same individuals. Pan \textit{et al.}~\cite{pan2023} compared their regional score
sequence only with the published Braak staging, whereas Feng \textit{et al.}~\cite{feng2022}, whose
predictive model we discussed in Section~\ref{sec:domain3e}, correlated its
deep learning MRI score with postmortem measures in a subsample and found it
tracked tau pathology (Braak staging, $r = 0.40$) but not amyloid (Thal phase,
$r = 0.20$, not significant). That asymmetry is expected. Structural MRI measures neurodegeneration, and tau
topography tracks neurodegeneration far more closely than amyloid does. Such validation is therefore achievable with existing autopsy-linked
cohorts: region-level maps from a cross-sectional diagnostic model have been
compared with autopsy findings~\cite{qiu2022}, but we did not identify a comparable
test for attribution maps from longitudinal models. Future work should evaluate
whether attention maps from longitudinal models reproduce the
entorhinal-to-hippocampal-to-cortical spread established by postmortem studies.

\subsubsection{Modality-Specific Timescales Are Rarely Modeled}

Multimodal architectures~\cite{lee2019multimodal,wang2024,dao2025} report performance gains over single-modality baselines. However, modalities evolve on different timescales: amyloid
PET changes slowly over years, while cognitive scores fluctuate within months.
Lee \textit{et al.}~\cite{lee2019multimodal} give each modality its own recurrent
encoder, but none of the frameworks we reviewed represents the different timescales
of the modalities explicitly. Encoders that model each modality at its own sampling
rate and timescale remain underexplored.

\subsubsection{Calibration Is Rarely Reported}
\label{sec:calibration}

The predictive studies in this review report discrimination, whether
AUC, balanced accuracy, or concordance index. We did not identify a calibration plot, slope, or intercept in the studies we
reviewed. Zhang \textit{et al.}~\cite{zhang2026} and Mirabnahrazam \textit{et al.}~\cite{mirabnahrazam2023} report time-dependent and integrated Brier scores, which
combine calibration and
discrimination and so do not isolate calibration. The gap matters because the two
properties are distinct: a model can rank patients correctly while
producing absolute risks that are systematically too high or too low. A clinician using a predicted risk to plan counseling or follow-up intensity needs
to know whether a stated 40\% three-year risk means forty patients in a hundred,
not merely that this patient ranks above another. A prognostic estimate alone does
not establish eligibility for, or likely benefit from, treatment.

Calibration plots, slope, and intercept assess the accuracy of absolute risks; censoring-aware Brier
scores summarize overall prediction error; decision-curve analysis evaluates net
benefit for a defined decision. All are standard in clinical prediction research. Without them, reported performance says little about clinical usefulness.

\subsubsection{Prospective Evaluation in Routine Care Is Lacking}
\label{sec:prospective}

Most predictive studies used retrospective data, and the large majority report no
external-cohort evaluation. For longitudinal forecasting, the closest design to
clinical prospective evaluation is the TADPOLE challenge~\cite{marinescu2021}, which scored forecasts against ADNI visits acquired after submission;
an earlier recurrent version of the model of Nguyen \textit{et al.}~\cite{nguyen2020} was ranked fifth of 53 entries. That is a prospective test, but within
a research cohort. We identified no prospective evaluation of a longitudinal MRI model
deployed in routine clinical care, with the variable scan intervals, heterogeneous scanner
hardware, and incomplete data that such a setting entails.

\subsection{Limitations of This Review}
Several limitations of our own approach warrant acknowledgment. First, the
search used PubMed, IEEE Xplore, Google Scholar, and the proceedings listed in
Section~\ref{sec:scope}; databases such as Embase and Web of Science were not
queried, and some relevant work may have
been missed. Second, only English-language publications were included,
introducing potential language bias. Third, the March 2026 cutoff means very recent work is not represented, and only
peer-reviewed studies are included. 

\subsection{Open Challenges and Future Research Directions}
\label{sec:open_challenges}

The problems we consider most consequential are stated as questions in the
Outstanding Questions box and elaborated briefly here.

Harmonization is applied routinely to multisite data. Longitudinal ComBat~\cite{beer2020} extends the
original ComBat formulation to repeated measures, and learned variants such as
DeepComBat~\cite{hu2024deepcombat} relax its linearity assumptions. Evidence that
harmonization helps does exist: applied to longitudinal ADNI cortical-thickness data and in simulation,
longitudinal ComBat removed additive and multiplicative scanner effects and detected
longitudinal change with more power than cross-sectional ComBat~\cite{beer2020}.

What remains unestablished is the downstream consequence for the quantities
central to this review. None of the predictive studies we reviewed reports atrophy-rate sensitivity or
conversion-prediction performance with and without harmonization on the same
cohort. In cross-sectional data, a deep harmonization model that removed more
dataset differences than ComBat also removed information needed to predict MMSE and
diagnosis unless it was additionally trained to preserve those predictions~\cite{an2022}. The
possibility that harmonization removes disease-related variance along with scanner
variance is therefore plausible but untested for atrophy rates and conversion
prediction.

Subtype heterogeneity is documented in Domain~2, with model-dependent subtype
numbers, and with few exceptions is not modeled in Domain~3. ADNI's demographic narrowness
(Supplementary Table~S1) limits how far any ADNI-derived accuracy figure
generalizes to a broader clinical population. Clinical subgroup results exist, such
as prognostic accuracy in amyloid-positive MCI~\cite{li2019survival}, but
performance across demographic groups remains insufficiently characterized.
Finally, models such as
DISCLOSE~\cite{disclose2025} and the AD Course Map~\cite{adcoursemap2023}
already assign individualized trajectories, yet none of the studies we reviewed engages with
health literacy, liability for false prediction, or insurance discrimination.
These questions need answers before deployment, not after it.

\section{Conclusion and Outlook}
\label{sec:conclusion}

Longitudinal structural MRI has evolved from a tool for measuring pairwise
anatomical change into a framework for representing disease trajectories and
forecasting clinically relevant outcomes. In our reading, the most durable contribution of the field is not a particular
architecture but the shift from diagnostic
categories toward patient position, rate of change, and heterogeneity along a
disease course. Classical morphometric methods remain the established basis for reproducible atrophy
quantification, while progression models show how disease stage, latent time, and subtype structure can
organize longitudinal information beyond static labels.

The next stage should focus less on incremental benchmark gains and more on
evidence quality. Predictive studies need leakage-safe development, clearly
defined horizons and endpoints, testing in independent cohorts without retraining,
calibration and uncertainty reporting, and direct comparison across sites and
patient subgroups. Subtype-aware prediction and longitudinal pretraining matter
particularly, because current models often pool heterogeneous patients and underuse the temporal information already present in serial scans.

Clinical interpretation also requires sharper boundaries. T1-weighted atrophy
measures should be distinguished from the sequences used for amyloid-related
imaging-abnormality surveillance, and treatment-related changes in whole-brain
volume or ventricular size should not be read directly as neurodegeneration or treatment failure, since their
mechanism remains contested. Structural MRI is best viewed as complementary to
pathology-specific biomarkers: it characterizes where and how quickly
neuroanatomy changes as the disease progresses, including before symptom onset. A coordinated move toward
reproducible, calibrated, transportable, and prospectively evaluated models would
make longitudinal MRI more useful for trial design, prognostic
stratification, and individualized clinical decision support. The Outstanding
Questions box sets out what we consider the most consequential of the unresolved
problems.

\section*{Acknowledgment}
The authors used Claude (Anthropic) to assist with language editing and with
\LaTeX{} and reference formatting. The authors reviewed and verified all
AI-assisted output and take full responsibility for the content of this article.

%% -----------------------------------------------------------------------
\bibliographystyle{IEEEtran}
\bibliography{references}

\end{document}